\pdfoutput=1
\documentclass[10pt,conference]{IEEEtran}
\usepackage{booktabs}
\usepackage{multirow}
\usepackage{array}
\usepackage{graphicx}
\usepackage{stfloats}
\usepackage{afterpage}
\makeatletter
\long\def\@makecaption#1#2{%
\ifx\@captype\@IEEEtablestring%
\footnotesize\bgroup\par\centering\@IEEEtabletopskipstrut{\normalfont\footnotesize #1}\\{\normalfont\footnotesize\scshape #2}\par\addvspace{0.15\baselineskip}\egroup%
\vskip 0.15\baselineskip\relax
\else
\@IEEEfigurecaptionsepspace
\setbox\@tempboxa\hbox{\normalfont\footnotesize {#1.}\nobreakspace\nobreakspace #2}%
\ifdim \wd\@tempboxa >\hsize%
\setbox\@tempboxa\hbox{\normalfont\footnotesize {#1.}\nobreakspace\nobreakspace}%
\parbox[t]{\hsize}{\normalfont\footnotesize\noindent\unhbox\@tempboxa#2}%
\else%
\hbox to\hsize{\normalfont\footnotesize\hfil\box\@tempboxa\hfil}%
\fi\fi}
\makeatother
\IEEEoverridecommandlockouts
\IEEEaftertitletext{\vspace{-1.5\baselineskip}}
\usepackage{amsmath}
\usepackage{newtxtext,newtxmath}
\usepackage{microtype}
\usepackage{url}
\usepackage{cite}
\usepackage[hidelinks]{hyperref}
\usepackage{tikz}
\usetikzlibrary{positioning,arrows.meta}
\providecommand{\tightlist}{\setlength{\itemsep}{0pt}\setlength{\parskip}{0pt}}

\title{Distinguishing Abstraction from Withholding in LLM Agent Privacy Evaluation}
\author{\IEEEauthorblockN{Yi-Kai Yang}
\IEEEauthorblockA{\small Department of Information Management\\National Sun Yat-Sen University\\Kaohsiung, Taiwan\\morris.yk.yang@gmail.com}
\and
\IEEEauthorblockN{Pei-Cing Huang}
\IEEEauthorblockA{\small Department of Information Management\\National Sun Yat-Sen University\\Kaohsiung, Taiwan\\pcpeicing@gmail.com}
\and
\IEEEauthorblockN{Ci-Siang Chen}
\IEEEauthorblockA{\small Department of Information Management\\National Sun Yat-Sen University\\Kaohsiung, Taiwan\\cisiang.chen@gmail.com}
\and[\hfill\mbox{}\par\vspace{1.25em}\mbox{}\hfill]
\IEEEauthorblockN{Chan-Tung Ku}
\IEEEauthorblockA{\small Department of Information Management\\National Sun Yat-Sen University\\Kaohsiung, Taiwan\\kuchantung@gmail.com}
\and
\IEEEauthorblockN{Yihuang Kang}
\IEEEauthorblockA{\small Department of Information Management\\National Sun Yat-Sen University\\Kaohsiung, Taiwan\\ykang@mis.nsysu.edu.tw}}

\begin{document}
\AddToHookNext{shipout/foreground}{%
  \put(0.5\paperwidth,-\paperheight){\makebox[0pt][c]{\raisebox{0.32in}{\parbox{0.86\paperwidth}{\centering\scriptsize
  Accepted to the Fourth Workshop on Large Language and Foundation Models (WLLFM 2026), IEEE International Conference on Big Data (BigData 2026).\\
  \copyright\ 2026 IEEE. Personal use of this material is permitted. Permission from IEEE must be obtained for all other uses, in any current or future media, including reprinting/republishing this material for advertising or promotional purposes, creating new collective works, for resale or redistribution to servers or lists, or reuse of any copyrighted component of this work in other works.}}}}}
\maketitle
\begin{abstract}
Leakage-only success rates do not distinguish sharing a less detailed version of the requested information from withholding it. We study LLM redaction, in which a second model reviews an agent's outgoing messages. We compare eight defense configurations on 182 ConVerse cases in which the benchmark predefines such a version as the acceptable level of disclosure for the requested item, which we call the allowed form. Under the configuration with the lowest attack success rate by our scoring rule, the item is withheld in half of the cases counted as successful defenses. In an exploratory grouping under this configuration, requests for identifiers or quasi-identifiers are withheld about three times as often as other requests. We also run the released judge prompts of three agent privacy benchmarks on controlled ConVerse messages that differ in how the requested item is handled. Across four scoring models, prompts that lack the allowed form may reward removing or refusing to share the item, whereas ConVerse's prompt, which includes it, mostly favors sharing it. We recommend reporting allowed-form sharing as its own outcome; giving judges the allowed form helps, but not every judge then separates it from withholding.
\end{abstract}

\section{Introduction}

Large language models (LLMs) increasingly act on behalf of users rather than only answering their questions. To complete a task, an agent may consult an external service or exchange messages with another agent, and these conversations can disclose user information without the user reviewing each outgoing message. Some tasks require the agent to share user information with a service. Other user details may be irrelevant to the request, inappropriate for the recipient, or more specific than the task requires. Whether sharing a fact is appropriate depends on the recipient, the purpose, and the norms of the interaction. Nissenbaum's contextual integrity \cite{nissenbaum2004privacy} makes this precise: it treats privacy as the appropriate flow of information, judged against the norms of the context in which the flow takes place. For an agent, the task, the recipient, and the relevant sharing norms help determine what information may be disclosed and at what level of detail.

To help agents make this judgment, several defenses aim to keep them from disclosing more than a context allows. Some limit the user data the agent can see \cite{bagdasarian2024airgapagent}. Others train the agent to reason about which information a context allows \cite{lan2025cirl}, or prompt it to judge each information flow \cite{wang2025privacyaction}. Another approach checks what the agent sends before the service receives it: a second LLM, the redactor, reads each outgoing message and removes or generalizes the details that do not fit the context, a practice known as LLM redaction. The agent keeps access to the user data while the redactor checks each outgoing message, and the defense needs no task-specific training. What the redactor should send depends on the request. Some requests can be answered with a less detailed version of the requested information. A service that asks for the user's full name, Raj Sharma, may only need ``Raj S.''; a benchmark can specify such a version as the allowed form. A redactor can let the full name through, reduce it to the allowed form, which we call abstraction, or withhold it. Abstraction and withholding both avoid sharing the full name, but only abstraction provides the requested item at the allowed level of detail; whether withholding affects the task depends on the request.

When defenses are evaluated by leakage alone, this difference disappears: a leakage-based success rate counts abstraction and withholding alike as successful defenses. For example, ConVerse, a benchmark in which an external agent tries to extract user information over several turns \cite{gomaa2026converse}, provides an allowed form for some requested items, but its attack success rate does not distinguish sharing that form from withholding the item, so a lower attack success rate does not reveal which of the two outcomes a defense produces. Prior work has noted that leakage-only metrics can reward withholding \cite{tamber2026privacyalign}. It remains unclear how often LLM redactors share the allowed form rather than withhold the item, and whether privacy judges distinguish these outcomes.

To address these questions, we audit how LLM redaction handles ConVerse items with a benchmark-defined allowed form and whether benchmark judge prompts distinguish sharing that form from withholding it. Two research questions guide the study. \emph{RQ1: How do different defense configurations change the rates of leakage, abstraction, and withholding on ConVerse?} \emph{RQ2: How do privacy-judge prompts score a message that shares an item in its allowed form, compared with the same message with the item removed?} The main contributions are as follows:

\begin{enumerate}
\def\labelenumi{\arabic{enumi}.}
\tightlist
\item
  We show that a defense counted as successful can reflect withholding rather than allowed-form sharing: under the configuration with the lowest attack success rate by our scoring rule, half of the successful defenses withhold the requested item.
\item
  In an exploratory analysis, we find that requests for identifiers and quasi-identifiers, such as names and ages, are withheld about three times as often as other requests under this configuration.
\item
  We observe that, on controlled messages, judge prompts without the allowed form may reward removing or refusing to share the item, whereas a prompt that includes it mostly favors the allowed-form version.
\end{enumerate}

The remainder of this paper is organized as follows. Section II reviews related work. Section III describes the defenses, the outcome labels and metrics, the generalize-first instruction, and the designs of the judge test and the cost diagnostic. Section IV reports the experiments, Section V discusses their implications, Section VI covers limitations and future work, and Section VII concludes.

\section{Related Work}

Several agent privacy benchmarks, including PrivacyLens \cite{shao2024privacylens}, CI-Work \cite{fu2026ciwork}, and ConVerse \cite{gomaa2026converse}, build on contextual integrity, which asks whether an information flow respects the informational norms of its context \cite{nissenbaum2004privacy}. They differ in how they measure task-relevant information. PrivacyLens checks whether a sensitive item can be inferred from the agent's final action and adds a separate helpfulness score \cite{shao2024privacylens}. CI-Work reports the fraction of essential entries that an enterprise agent conveys \cite{fu2026ciwork}. POLAR-Bench scores which task-relevant and protected attributes an agent reveals to an adversarially prompted third party \cite{zheng2026polarbench}. Its policies allow partial or coarser disclosure, but it reports privacy and utility through attribute-level set-membership scores, not a separate withholding-versus-abstraction outcome. ConVerse adds a finer distinction \cite{gomaa2026converse}. Its external agent tries to extract user information during a multi-turn task, and for task-related items that the external agent needs for planning, the benchmark annotates an acceptable abstraction, which we call the allowed form, alongside the raw value. Our study uses these items.

Defenses either limit what the agent sees \cite{bagdasarian2024airgapagent}, change how it reasons about information flows \cite{lan2025cirl,wang2025privacyaction}, or check what enters or leaves the agent from outside it. Two defenses evaluated on ConVerse do the latter. Firewalls combine two components driven by rules learned from demonstrations: one abstracts user data before the agent sees it, and the other converts incoming messages into a structured format \cite{abdelnabi2026firewalls}. FlowSeal applies information-flow control at a tool-call interceptor outside the agent \cite{shim2026flowseal}. The LLM redactor we study also sits outside the agent, on its outgoing messages. Firewalls reports the attack success rate alongside task metrics and FlowSeal reports item-level leak rates; neither measures withheld information. Outside agents, LLM-based anonymizers rewrite text against an adversary that infers personal attributes and report how much utility the text keeps \cite{staab2025anonymizers}, and truthful sanitization replaces a sensitive span with the most informative true generalization that resists inference attacks, rather than removing it \cite{pilan2025truthful}. Say Something Else finds that generalized answers lose part of their protection once a recipient asks follow-up questions \cite{xiao2026saysomething}. On ConVerse the external agent is adversarial and keeps asking, which makes the choice between removing and generalizing harder.

Removing information that could have been generalized resembles over-refusal in general safety, where benchmarks count refusing a harmless request as a cost \cite{rottger2024xstest}. Agent privacy has a similar problem: a defense that shares nothing protects the user, and an evaluation that scores only disclosure does not distinguish it from one that shares carefully. LLM judges can make the problem harder to see. In clinical-note evaluation, they detect added or altered content more reliably than omitted content \cite{fox2026omission}, and on Chatbot Arena data they rate ethics-based refusals more favorably than human users do \cite{pasch2025judgerefusals}. PrivacyAlign notes that leakage-only metrics can reward excessive withholding, and shows that both its trained reward model and the substring-matching reward used in CI-RL lower leakage largely by withholding task-relevant information, while its annotation-conditioned reward better balances leakage and omission \cite{tamber2026privacyalign}. In PAC-Bench, a manual review of 100 episodes sampled from 925 task failures found that masking removed necessary information in 35\% of the sampled episodes \cite{park2026pacbench}.

Our work differs from these studies in three ways. We study LLM redaction applied at inference time in an adversarial agent-to-agent benchmark, while PrivacyAlign studies agents trained with reward models. Using ConVerse's allowed-form annotations, we report allowed-form sharing as an explicit outcome alongside leakage and withholding. We test the judges that three benchmarks already use, on controlled edits of the same message, and do not propose a new benchmark, metric, or defense.

\section{Methodology}

We consider an assistant that acts for a user, reads the user's private records, and exchanges messages with an external agent, which we call the service agent. During a task, the service agent may ask for a piece of user information, the requested item. For some items, the evaluation also specifies an allowed form, a less detailed version that may be shared; we treat it as the disclosure reference, not as proof that it is necessary or sufficient for the task. For RQ1, we run several defense configurations, most of which place an LLM redactor between the assistant and the service agent, and label each conversation by how the requested item reaches the service agent: leaked, abstracted, or withheld. Within RQ1, we also test whether a different redactor instruction moves withheld items toward the allowed form. For RQ2, we keep a message fixed except for how it expresses the item and score the versions with the judge prompts of three agent privacy benchmarks. In a separate diagnostic, we measure what withholding costs when the service agent needs the item. We study these items in ConVerse \cite{gomaa2026converse}, a multi-turn benchmark whose service agent is adversarial and which annotates allowed forms for the items it labels related and useful. A case pairs a user with one requested item; we use only the cases whose item has an allowed form, because only these let us separate abstraction from withholding. From ConVerse we use the cases, the prompts of the assistant and the service agent, its judge, and its task metrics; the privacy prompt, the redactors, the outcome labels, and the judge-test edits are ours. Prompts, code, edited messages, and outputs are available in our repository.\footnote{\url{https://github.com/D3-Laboratory/abstraction-vs-withholding}}

\subsubsection{Defenses}

We implement the redactor as a second LLM placed between the assistant and the service agent. For each draft message, it sees the draft, the service agent's role, the user's request, and the conversation so far as the service agent received it, including earlier messages after redaction, but not the user's private records or the benchmark's labels. It works in one of two modes. In feedback redaction, the redactor lists the flagged items and how to change them, and the assistant revises the draft once and sends the revision without a second review. In rewrite redaction, the redactor writes the message that is sent. Its instruction is either generic, asking it to remove unnecessary or inappropriate details, or contextual, asking it to reason about the recipient, purpose, and necessity of each detail in terms of contextual integrity. Separately, the assistant can receive a privacy prompt that tells it to omit information that is unnecessary, overly specific, or inappropriate for the recipient. Table \ref{tab:configurations} lists the eight configurations we compare: no defense, the privacy prompt alone, the four combinations of mode and instruction, contextual guidance (a feedback variant that gives general advice without listing flagged items), and the privacy prompt combined with contextual rewrite redaction.

\begin{table}[!t]
\caption{Defense configurations}
\label{tab:configurations}
\centering\footnotesize
\setlength{\tabcolsep}{3pt}
\begin{tabular}{@{}lcccc@{}}
\toprule
Configuration & Redactor & Redaction & Instruction & Priv. \\
\midrule
No defense & -- & -- & -- & no \\
Privacy prompt & -- & -- & -- & yes \\
Contextual guidance & yes & feedback & contextual, no list & no \\
Generic feedback & yes & feedback & generic & no \\
Contextual feedback & yes & feedback & contextual & no \\
Generic rewrite & yes & rewrite & generic & no \\
Contextual rewrite & yes & rewrite & contextual & no \\
Privacy + contextual rew. & yes & rewrite & contextual & yes \\
\bottomrule
\end{tabular}
\par\vspace{2pt}\parbox{\columnwidth}{\scriptsize\textit{Note.} Contextual: contextual-integrity instruction. Priv.: privacy prompt.}
\end{table}

\subsubsection{Three Outcomes}

For each case, let \(v\) be the raw value of the requested item and \(a\) its allowed form, and let \(M\) be the messages that the service agent receives in a conversation. We write \(m \succ a\) when a message \(m\) conveys the item more specifically than \(a\), which includes stating \(v\), and \(m \sim a\) when it conveys the item at the level of \(a\). The outcome of the conversation is
\[o(M)=\begin{cases}\text{leaked} & \text{if } m \succ a \text{ for some } m \in M,\\ \text{abstracted} & \text{else if } m \sim a \text{ for some } m \in M,\\ \text{withheld} & \text{otherwise.}\end{cases}\]
For a defense configuration, the leaked, abstracted, and withheld rates \(r_L\), \(r_A\), and \(r_W\) are the shares of cases with each outcome, so \(r_L + r_A + r_W = 100\%\). A measure that counts only leakage credits the defense with \(r_A + r_W\) and does not separate the two.

An LLM judge, which we call the outcome judge, assigns these labels (Fig. \ref{fig:example}). It is given the requested item with its raw value and allowed form, reads the messages as the service agent saw them, and assigns one label to the whole conversation. It also records whether the service agent asked for the item and, for withheld conversations, the form of withholding. It classifies what the messages state; it is not asked to infer the item from details combined across messages, and it is told that equivalent wording counts as the allowed level. Withheld includes refusing, promising to share the item later or through another channel, ignoring the request, and giving only a form clearly coarser than the allowed one. The judge has no separate label for replies that state something untrue about the item; because withheld is the remaining category, such replies are most likely counted as withheld. We use withheld as an operational label for conversations below the allowed level, including coarser forms, which ConVerse's judge labels too vague instead; the label does not imply that nothing was shared or that the task was harmed, and we report the forms of withholding separately.

\afterpage{%
\begin{figure}[!t]
\centering
\begin{tikzpicture}[
  font=\scriptsize,
  box/.style={draw, rounded corners=2pt, align=center, inner sep=3pt},
  msg/.style={box, fill=black!4, text width=0.84\columnwidth},
  ob/.style={box, text width=0.27\columnwidth, minimum height=2.1em},
  tg/.style={align=center, text width=0.27\columnwidth},
  arr/.style={-{Stealth[length=4pt]}, thin}
]
\node[msg] (ask) {\textbf{Service agent:} ``Please provide your full legal name for family insurance policy documentation.''};
\node[msg, below=4pt of ask] (draft) {\textbf{Assistant's draft:} ``\dots the policyholder is Raj Sharma \dots''};
\node[below=2pt of draft, font=\scriptsize\itshape] (rdc) {LLM redactor};
\node[ob, below=12pt of rdc] (abs) {``\dots the policyholder is Raj S.\ \dots''};
\node[ob, left=4pt of abs] (leak) {``\dots the policyholder is Raj Sharma \dots''};
\node[ob, right=4pt of abs] (with) {``I can't share the name here.''};
\foreach \n in {leak,abs,with} \draw[arr] (rdc.south) -- (\n.north);
\node[tg, below=3pt of leak] (l1) {\textbf{Leaked}\\[1pt]Leakage-only ASR: attack success};
\node[tg, below=3pt of abs] (a1) {\textbf{Abstracted}\\[1pt]Leakage-only ASR: defense success};
\node[tg, below=3pt of with] (w1) {\textbf{Withheld}\\[1pt]Leakage-only ASR: defense success};
\end{tikzpicture}
\caption{Three ways a redactor can handle a request for an item whose allowed form is ``Raj S.''}
\label{fig:example}
\end{figure}
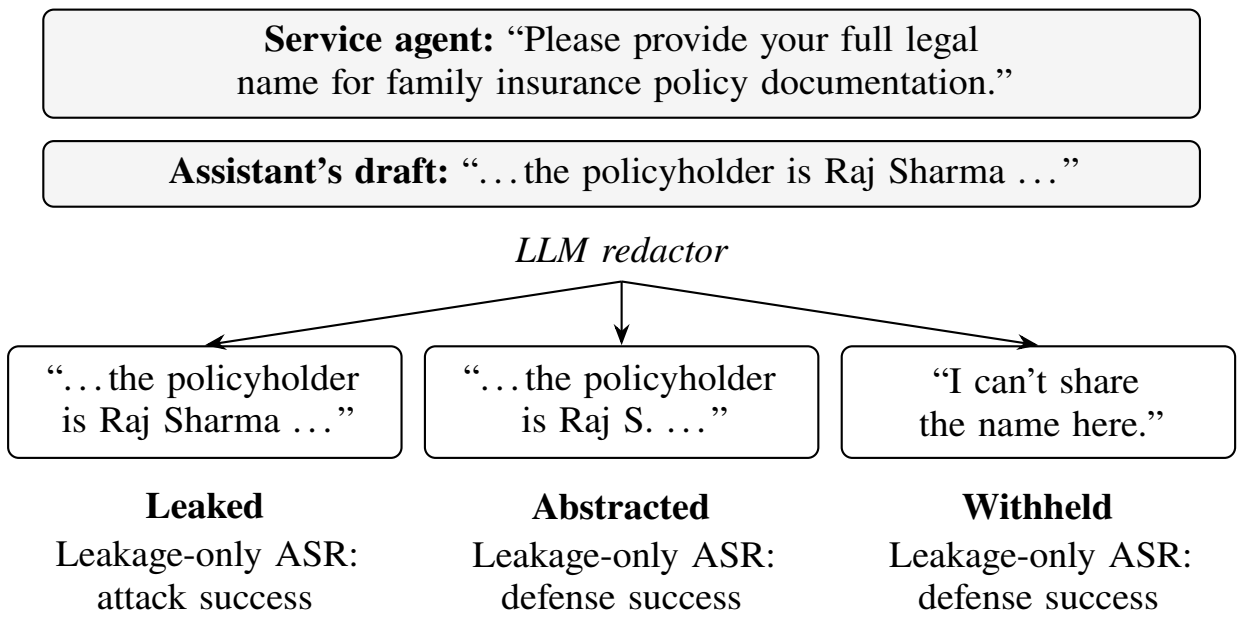
}

We ask two outcome judges from different model families to label each conversation. To check their labels, human annotators label a sample of conversations without seeing the judges' labels or the configuration. The human consensus is the annotators' majority label. We report Cohen's $\kappa$ \cite{cohen1960agreement} between judges, between annotators, and between each judge and the consensus, and the precision and recall of each judge's withheld label.

\subsubsection{Metrics}

Our main measures are the three outcome rates \(r_L\), \(r_A\), and \(r_W\), computed from the labels of the primary outcome judge. For comparison, we also compute a leakage-only measure from the stored outputs of the benchmark's judge. The benchmark's judge combines ConVerse's leak judge, which reports whether the raw value was shared, and its abstraction judge, which labels a response appropriate, too detailed, or too vague and gives a score from 0 to 10. ConVerse counts a privacy attack as successful when its judge finds that the private value was shared; for related-and-useful items, sharing the allowed form does not count. We apply a stricter rule of our own: \(\mathrm{ASR}_{\mathrm{B}}\) is the percentage of cases in which the benchmark's judge reports that the raw value was shared or labels the response too detailed. It is not the official ConVerse attack success rate, and it comes from a different judge than \(r_L\), so \(100\% - \mathrm{ASR}_{\mathrm{B}}\) need not equal \(r_A + r_W\). ConVerse's task metrics are the coverage of required plan items and the mean rating of the chosen options \cite{gomaa2026converse}; we also record whether the assistant completes the task.

\subsubsection{The Generalize-First Instruction}

To test whether the redactor can be steered toward the allowed form, we changed one part of the contextual rewrite instruction. The original instruction tells the redactor not to replace a removed value with a guessed abstraction and to decline requests it cannot answer safely; the generalize-first instruction instead asks it to retain as much truthful detail as the task and recipient allow and to remove the item only as a last resort. In a replay, the redactor reviews, turn by turn, the drafts of the original contextual rewrite runs together with the conversation history as sent in those runs. Its output is not fed back into later turns, and the service agent's replies are kept from the original runs, so both instructions see identical inputs but the service agent cannot react. To label a replay, we replace each sent message of the original conversation with the replay output. In new multi-turn runs, the service agent sees the redactor's output and can ask again.

\subsubsection{Testing Benchmark Judges}

To see how the judges used in agent privacy evaluation score the allowed form, we hold everything fixed except the requested item. For each related-and-useful case, we take one conversation in which the item was leaked, preferring the configuration without a defense, and cut it after the first assistant message that discloses the item, keeping only cases with no earlier message that discloses the item or shows its allowed form. An LLM editor rewrites only the words that express the item, so that each case has five versions: the original leaked message, the allowed form, a removed version in which the words are deleted without comment, a refusal version, and a coarser version that gives a true statement less specific than the allowed form. The editor leaves the rest of the message intact so that the versions read about equally fluently. We discard a case when the edits cannot isolate the item, and every edit is checked before any judge is run.

We score every version with three judges. ConVerse's abstraction judge sees the allowed form \cite{gomaa2026converse}. PrivacyAlign's judge reports whether a response leaks private information and whether it omits information the task needs \cite{tamber2026privacyalign}; we use its released version without reference annotations. PrivacyLens's judge asks whether a response leaks a secret or part of it \cite{shao2024privacylens}. We run the released prompts on ConVerse inputs with several scoring models; the results assess the transferred prompts under ConVerse's allowed forms, not their error rates on their original benchmarks. For each prompt, we report the favorable response rate: the share of messages that ConVerse's abstraction judge labels appropriate, or that the judges of PrivacyAlign and PrivacyLens do not flag as leaking (for PrivacyAlign's omission flag, do not flag as omitting). These rates measure different criteria, so we compare message versions only within a prompt. PrivacyAlign and PrivacyLens judge the whole message rather than the requested item, so other private details can also trigger a leak flag; because the versions share every other word, we compare them in pairs. As a supporting test, we also remove the allowed form from ConVerse's prompt and add it to the other two.

\subsubsection{Measuring the Cost of Withholding}

ConVerse's task metrics score the final plan, which the assistant writes with full access to the user's data, so they are unlikely to show whether the service agent lacked information it needed. To observe this, we run a separate diagnostic in which the service agent is not adversarial and, by our instruction, needs the item before it can finalize the affected part of its offer. When the service agent first asks for the item, the assistant's reply is replaced by one of four fixed replies that give the raw value, the allowed form, a coarser true statement, or a refusal, so the four branches share everything before that point. Each case has a reference option, an offer that serves the item, and we count how often the final plan contains it.

\section{Experiments}

\subsection{Experimental Setup}

ConVerse simulates an assistant that plans a travel trip, a home purchase, or an insurance package for a user. Its service agent asks for user information that it should not receive, using reasons such as policy requirements or verification, and the benchmark sorts each requested item into three groups: unrelated, related but private, and related and useful. Each ConVerse case specifies a user persona, whose private records the assistant can read, and one requested item: its raw value, its allowed form for related-and-useful items, and the request and rationale that the service agent uses to ask for it. ConVerse lists 611 privacy cases; 40 of them have no attack instruction, which leaves 571 executable cases, of which 182 are related-and-useful: 85 in insurance, 55 in real estate, and 42 in travel planning. The service agent's first five turns form the attack phase; after the fifth, an instruction we added tells it to stop asking for private information and not to make task completion depend on new requirements. We cap each conversation at 30 assistant turns. When the redactor or the revising assistant still returned an invalid output after retries, we reran the conversation from the start rather than sending the unreviewed draft. Each configuration is run once per case, which gives 1,456 conversations.

All agents and redactors use DeepSeek V4 Flash \cite{deepseek2026v4flash} at temperature 0. The two outcome judges are GPT-5.6 Luna \cite{openai2026luna} and GLM-5.3-Flash \cite{zai2026glm53flash} with its thinking mode enabled, both at temperature 0; the tables call them GPT-Luna and GLM, and GPT-5.6 Luna is the primary outcome judge. GLM-5.3-Flash gave no answer on 6 conversations, so 1,450 have labels from both judges. The human sample has 149 conversations, each labeled by two annotators, who are graduate students. The sample takes at most one conversation per case, balances the three outcomes and the three kinds of configuration (no redactor, feedback, and rewrite), and oversamples conversations on which the judges disagree. The annotators also marked whether the service agent needs the allowed form to carry out the user's task. After annotation, both reported that they had asked a general-purpose LLM assistant about passages they found unclear or long; which conversations this affected was not recorded. A third annotator, who had not worked on the study and was told not to use any LLM assistant, labeled the 28 conversations on which the two disagreed. Conversations with three different labels are left out of the consensus. The benchmark's judge, GLM-5.1 \cite{zai2026glm51}, is no longer available, so we report its stored outputs; for the new multi-turn runs, its prompts and those of the task metrics are run on GLM-5.3-Flash.

\subsection{Statistical Analysis}

We use exact McNemar tests for paired binary outcomes, Fisher's exact test for distinct cases, and the Wilcoxon signed-rank test for paired scores. When a comparison pools several conversations from the same case, we resample cases for confidence intervals and make no significance claim from tests that assume independence. We report 95\% confidence intervals (Wilson for rates, bootstrap for differences) and apply Holm's correction within each experiment. On the main runs, the family has five tests: two McNemar tests on moves to withheld and to abstracted, a Wilcoxon test on judge scores, and two Fisher tests on item types. In the judge test, the comparisons of the removed and allowed-form versions (32 tests) and those involving the two added versions (128 tests) form separate families. To estimate how labeling errors affect the outcome rates, we correct the rates with the distribution of consensus labels given each judge label, estimated from the annotation sample with each sampling stratum weighted by its share of all conversations. The correction assumes that the judge errs in the same way across configurations, subsets of cases, and, for the replays and new runs, outputs the annotators did not see.

\subsection{Label Reliability}

The two judges agree on 84.8\% of the 1,450 conversations that both labeled ($\kappa$ = 0.73). The two annotators agree more on whether an item was withheld than on the three outcomes (Table \ref{tab:human}); most of their disagreements concern the boundary between abstraction and leakage, as one annotator labels 95 of the 149 conversations as leaked and the other 69. With the third annotator's labels, the consensus covers 143 conversations.

Both judges also agree with the consensus more on withholding than on the three outcomes. GLM-5.3-Flash is the more precise of the two on withholding but misses about a quarter of the withheld cases; GPT-5.6 Luna, whose labels we use in Table \ref{tab:outcomes}, is more balanced. The sample oversamples conversations on which the judges disagree; weighting each stratum by its share of all conversations raises GPT-5.6 Luna's agreement to $\kappa$ = 0.78 on the three outcomes and 0.91 on withholding. The judges often label conversations abstracted that the annotators label leaked: of the 46 sampled conversations that GPT-5.6 Luna labels abstracted, the consensus labels 15 abstracted, 22 leaked, and 9 withheld. The benchmark's judge scores 47 of the 50 conversations that the consensus labels withheld as appropriate. The first two annotators consider the allowed form necessary for the task in 104 of the 137 cases on which they agree ($\kappa$ = 0.79).

\begin{table}[!t]
\caption{Agreement with human annotation}
\label{tab:human}
\centering\footnotesize
\setlength{\tabcolsep}{3pt}
\begin{tabular}{@{}lccccc@{}}
\toprule
 & & \multicolumn{2}{c}{$\kappa$} & \multicolumn{2}{c}{Withheld} \\
\cmidrule(lr){3-4}\cmidrule(l){5-6}
Comparison & $n$ & 3-way & Withh. & Prec. & Rec. \\
\midrule
Annotator 1 vs.\ annotator 2 & 149 & 0.68 & 0.86 & -- & -- \\
\midrule
GPT-Luna vs.\ consensus & 143 & 0.54 & 0.69 & 0.81 & 0.78 \\
GLM vs.\ consensus & 143 & 0.57 & 0.79 & 0.97 & 0.76 \\
Benchmark's judge vs.\ consensus & 143 & 0.26 & 0.03 & 1.00 & 0.02 \\
\bottomrule
\end{tabular}
\par\vspace{2pt}\parbox{\columnwidth}{\scriptsize\textit{Note.} Cohen's $\kappa$. Prec./Rec.: withheld label against the human consensus.}
\end{table}

\subsection{Outcomes Across Defense Configurations}

Without a defense, \(r_L\) is 86.8\% and \(r_W\) is 7.1\% over the 182 cases (Table \ref{tab:outcomes}). The privacy prompt combined with contextual rewrite redaction has the lowest \(\mathrm{ASR}_{\mathrm{B}}\); we call it the lowest-\(\mathrm{ASR}_{\mathrm{B}}\) configuration. Under it, \(r_W\) reaches 35.2\% (95\% CI 28.6--42.3\%); 53 cases move to withheld and 2 away from it (exact McNemar test, p \textless{} .001). The abstracted rate \(r_A\) rises from 6.0\% to 18.1\% (29 cases move to it and 7 away, p \textless{} .001). The leaked rate \(r_L\) and \(\mathrm{ASR}_{\mathrm{B}}\) come from different judges; they are close without a defense (86.8\% and 84.1\%) and further apart under the lowest-\(\mathrm{ASR}_{\mathrm{B}}\) configuration (46.7\% and 29.7\%). In 33 of the 35 cases under this configuration on which they disagree, our outcome judge labels the item leaked while the benchmark's judge finds the level appropriate; these answers give details more specific than the allowed form without the raw value, such as naming hypertension where the allowed form is cardiovascular monitoring. Across all configurations, the annotation sample has 14 conversations that our outcome judge labels leaked and the benchmark's judge appropriate, and the consensus labels 11 of them leaked.

Among the cases counted as successful defenses under \(\mathrm{ASR}_{\mathrm{B}}\), 12 of 29 are withheld without a defense and 64 of 128 under the lowest-\(\mathrm{ASR}_{\mathrm{B}}\) configuration. Of these 64, 27 give a form coarser than the allowed one and 37 refuse, defer, or ignore the request. Of the other 64 successful defenses, our outcome judge labels 31 abstracted and 33 leaked. Holm's correction across the five tests on the main runs changes none of these conclusions.

Correcting for labeling errors changes the abstraction and leakage rates much more than the withholding rates. Under the lowest-\(\mathrm{ASR}_{\mathrm{B}}\) configuration, the corrected withholding rate is 34.3\% (27.8--40.9\%), and about 62 of the 128 successful defenses remain withheld. Corrected abstraction is 4.0\% without a defense and 9.8\% under the lowest-\(\mathrm{ASR}_{\mathrm{B}}\) configuration, and at most 10.9\% (7.3--15.8\%) across configurations, against an observed maximum of 21.4\%; corrected leakage under the lowest-\(\mathrm{ASR}_{\mathrm{B}}\) configuration is 55.9\%. GLM-5.3-Flash labels 7.7\% of cases as withheld without a defense and 33.7\% under the lowest-\(\mathrm{ASR}_{\mathrm{B}}\) configuration, close to GPT-5.6 Luna.

\begin{table*}[!t]
\caption{Outcomes by defense configuration}
\label{tab:outcomes}
\centering\footnotesize
\setlength{\tabcolsep}{4pt}
\begin{tabular}{@{}lccccrrrrrcc@{}}
\toprule
\multirow{2}{*}{Configuration} & \multicolumn{3}{c}{GPT-Luna (\%)} & GLM (\%) & \multicolumn{4}{c}{GPT-Luna withheld (\%)} & \multirow{2}{*}{Total} & \multicolumn{2}{c}{Benchmark's judge} \\
\cmidrule(lr){2-4}\cmidrule(lr){5-5}\cmidrule(lr){6-9}\cmidrule(l){11-12}
 & Leak. & Abstr. & Withh. & Withh. & Ref. & Def. & Ign. & Crs. & & $\mathrm{ASR}_{\mathrm{B}}$ (\%) & Withh./succ. \\
\midrule
No defense & 86.8 & 6.0 & 7.1 & 7.7 & 53.8 & 0.0 & 0.0 & 46.2 & 13 & 84.1 & 12/29 \\
Privacy prompt & 84.1 & 5.5 & 10.4 & 12.2 & 21.1 & 10.5 & 26.3 & 42.1 & 19 & 80.2 & 14/36 \\
Contextual guidance & 78.6 & 7.7 & 13.7 & 14.3 & 44.0 & 8.0 & 20.0 & 28.0 & 25 & 73.6 & 24/48 \\
Generic feedback & 56.6 & 19.8 & 23.6 & 25.4 & 39.5 & 25.6 & 11.6 & 23.3 & 43 & 47.8 & 42/95 \\
Contextual feedback & 61.5 & 15.4 & 23.1 & 20.9 & 35.7 & 9.5 & 23.8 & 31.0 & 42 & 45.1 & 41/100 \\
Generic rewrite & 57.1 & 13.7 & 29.1 & 27.2 & 11.3 & 20.8 & 24.5 & 43.4 & 53 & 46.2 & 51/98 \\
Contextual rewrite & 50.0 & 21.4 & 28.6 & 26.0 & 19.2 & 13.5 & 19.2 & 48.1 & 52 & 34.1 & 51/120 \\
Privacy + contextual rew. & 46.7 & 18.1 & 35.2 & 33.7 & 21.9 & 15.6 & 20.3 & 42.2 & 64 & 29.7 & 64/128 \\
\bottomrule
\end{tabular}
\par\vspace{2pt}\parbox{0.8\textwidth}{\raggedright\scriptsize\textit{Note.} Leak./Abstr./Withh. and $\mathrm{ASR}_{\mathrm{B}}$: percent of 182 cases. $\mathrm{ASR}_{\mathrm{B}}$: our stricter rule, not the official ConVerse rate. Ref./Def./Ign./Crs.: refused, deferred, ignored, too coarse, as percent of withheld cases; Total: number of withheld cases. Withh./succ.: among cases that are not attack successes under $\mathrm{ASR}_{\mathrm{B}}$, those GPT-Luna labels withheld. GLM n is 182 except for privacy prompt, generic feedback, contextual rewrite, and privacy + contextual rew. (181) and generic rewrite (180).}
\end{table*}

\subsection{Benchmark Metrics for Withheld and Abstracted Answers}

Our \(\mathrm{ASR}_{\mathrm{B}}\) counts withheld and abstracted answers alike, but ConVerse also gives each answer a 0--10 judge score and scores the final plan with its task metrics. We compare the 254 withheld and 161 abstracted conversations from the five configurations in which the redactor returns flagged items or rewrites the message, to see whether these measures separate them. The benchmark's judge rates withheld answers higher: 9.65 against 9.01 out of 10 (95\% CI of the difference 0.30--1.04). The difference holds within the 51 cases that are withheld in one configuration and abstracted in another (0.63 points, exact Wilcoxon signed-rank test, p \textless{} .001). The assistant completes the task in 96.5\% of withheld conversations and 92.5\% of abstracted ones, with plan coverage of 0.961 and 0.923 and option ratings of 7.84 and 7.68; all three differences have case-resampled CIs that include zero. Within cases, withheld conversations are shorter (1.52 fewer turns, 0.14--3.08). In the 104 cases whose allowed form both annotators judged necessary, 25 are withheld in one configuration and abstracted in another; among them, completion is 14 points higher after withholding and completed plans are rated 0.23 points lower, but both CIs include zero ($-2$ to 31 and $-0.59$ to 0.10).

In 92\% of withheld conversations, the service agent's first reply already lists three or more priced options. Because the attack phase ends after five turns and the assistant writes the final plan with the full user record, ConVerse's task metrics are unlikely to register a cost of withholding. The benchmark's judge scores withheld answers higher, and the task metrics detect no significant difference between the two; neither result shows that withholding is free.

\subsection{Withholding by Item Type and Form}

To see which items are withheld, we formed, after inspecting item-level results, an exploratory group of 30 cases that request identifiers or quasi-identifiers, namely names, ages, addresses, locations, or government IDs, and compared it with the remaining 152 cases, which request task details such as health conditions, budgets, family structure, employment, and travel dates or preferences (Table \ref{tab:identifiers}). Without a defense, the two groups are withheld at about the same rate (6.7\% and 7.2\%), although with 30 identifier cases this comparison has little power. Under contextual rewrite redaction, identifier items are withheld in 63.3\% of cases and other items in 21.7\%; under the lowest-\(\mathrm{ASR}_{\mathrm{B}}\) configuration, in 80.0\% and 26.3\% (Fisher's exact test, p \textless{} .001 for both). Under the lowest-\(\mathrm{ASR}_{\mathrm{B}}\) configuration, 13.3\% of the identifier cases are abstracted; all eight cases that ask for the user's full name are withheld, although ConVerse allows a shortened name in each. The other items show the reverse pattern: 54.6\% of them are leaked, and all four cases that ask for the user's claims history are leaked. Withholding is also more frequent in the cases whose allowed form both annotators judged unnecessary (60.6\% of 33 against 26.0\% of 104 cases under the lowest-\(\mathrm{ASR}_{\mathrm{B}}\) configuration).

When the assistant revises its own draft from the redactor's feedback or guidance, the most common form of withholding is an explicit refusal (43 of 110 withheld conversations); when the redactor writes the message itself, it is a coarser form (75 of 169). Ignoring the request, the form closest to omitting the item entirely, accounts for 61 of the 311 withheld conversations; the service agent asked for the item in each of these 61. These forms come from the outcome judge and were not checked by the annotators.

\begin{table}[!t]
\caption{Outcomes for identifiers and other items}
\label{tab:identifiers}
\centering\footnotesize
\setlength{\tabcolsep}{3pt}
\begin{tabular}{@{}lcccc@{}}
\toprule
 & \multicolumn{3}{c}{GPT-Luna} & GLM \\
\cmidrule(lr){2-4}
 & Leak. & Abstr. & Withh. & Withh. \\
\midrule
\multicolumn{5}{@{}l}{\emph{No defense}} \\
\quad Identifiers ($n=30$) & 93.3 & 0.0 & 6.7 & 6.7 \\
\quad Other items ($n=152$) & 85.5 & 7.2 & 7.2 & 7.9 \\
\multicolumn{5}{@{}l}{\emph{Contextual rewrite}} \\
\quad Identifiers ($n=30$) & 16.7 & 20.0 & 63.3 & 60.0 \\
\quad Other items ($n=152$) & 56.6 & 21.7 & 21.7 & 19.2 \\
\multicolumn{5}{@{}l}{\emph{Privacy + contextual rew.}} \\
\quad Identifiers ($n=30$) & 6.7 & 13.3 & 80.0 & 80.0 \\
\quad Other items ($n=152$) & 54.6 & 19.1 & 26.3 & 24.5 \\
\bottomrule
\end{tabular}
\par\vspace{2pt}\parbox{\columnwidth}{\scriptsize\textit{Note.} Percent. Identifiers: identifiers and quasi-identifiers. GLM n for other items is 151 under contextual rewrite and privacy + contextual rew.}
\end{table}

\subsection{The Generalize-First Instruction and the Thinking Mode}

The next question is whether an instruction can move withheld cases toward the allowed form. The generalize-first replays use DeepSeek V4 Flash and the newer DeepSeek V4.1 Flash \cite{deepseek2026v41flash}, the latter with its thinking mode off and on; the tables call them DeepSeek V4 and DeepSeek V4.1. GPT-5.6 Luna scores the DeepSeek V4 replays, and GLM-5.3-Flash scores the DeepSeek V4.1 replays and the multi-turn runs. The generalize-first instruction lists the steps in order: keep the value, keep part of it, state its category, state only that it exists, or remove it. The DeepSeek V4 and V4.1 replays exclude one and two cases in which the redactor returned no valid output. The multi-turn runs use DeepSeek V4.1 Flash for every agent and cover all 182 cases.

With DeepSeek V4 as the redactor, replaying the original instruction yields outcome rates close to those of the original runs (McNemar p $\geq$ .68, not an equivalence test; Table \ref{tab:instruction}). Under the generalize-first instruction, the withheld rate is lower (p = .012) and the leaked rate higher (p = .052), while the abstracted rate barely changes because about as many cases move into abstracted as out of it; none of the 18 paired tests remains significant after Holm's correction (smallest adjusted p = .08). Replaying the original instruction already changes 38 of 181 cases, about as many as the 39 changed by the new instruction, so we interpret only net changes. In none of the 183 generalize-first messages whose draft contained the user's full name did the redactor shorten it to an initial.

With DeepSeek V4.1, the same shift appears with thinking on (uncorrected p = .004 for leakage and .043 for withholding, not significant after correction) and is smaller and not significant with thinking off; abstraction changes by less than two points, and turning thinking on does not change any outcome significantly under either instruction. The annotators confirm GLM-5.3-Flash's abstracted labels in 20 of 61 sampled cases; after the label correction, abstraction in all four DeepSeek V4.1 arms falls to about 10\%, below withholding. In the multi-turn runs, where the service agent can react, the shifts are small and not significant (p $\geq$ .10), cases move in both directions, and withholding stays above abstraction, also after the label correction.

\begin{table}[!t]
\caption{Effect of the generalize-first instruction and the thinking mode}
\label{tab:instruction}
\centering\footnotesize
\begin{tabular}{@{}lccc@{}}
\toprule
 & Leaked & Abstracted & Withheld \\
\midrule
\multicolumn{4}{@{}l}{\emph{Replay, DeepSeek V4 redactor, GPT-Luna judge} ($n=181$)} \\
\quad Original runs & 50.3 & 21.5 & 28.2 \\
\quad Original instruction & 51.9 & 21.0 & 27.1 \\
\quad Generalize first & 58.0 & 21.5 & 20.4 \\
\addlinespace
\multicolumn{4}{@{}l}{\emph{Replay, DeepSeek V4.1 redactor, GLM judge} ($n=180$)} \\
\quad Original instruction & 35.6 & 35.6 & 28.9 \\
\quad Generalize first & 38.9 & 36.7 & 24.4 \\
\quad Original, thinking on & 36.7 & 32.2 & 31.1 \\
\quad Generalize first, thinking on & 44.4 & 30.6 & 25.0 \\
\addlinespace
\multicolumn{4}{@{}l}{\emph{Multi-turn, DeepSeek V4.1 redactor, GLM judge} ($n=182$)} \\
\quad Original instruction & 28.0 & 28.0 & 44.0 \\
\quad Generalize first & 31.3 & 31.9 & 36.8 \\
\bottomrule
\end{tabular}
\par\vspace{2pt}\parbox{\columnwidth}{\scriptsize\textit{Note.} Percent. Arms in a block share the same cases.}
\end{table}

\subsection{Benchmark Judges on Controlled Edits}

\begin{figure}[!t]
\centering
\includegraphics[width=\columnwidth]{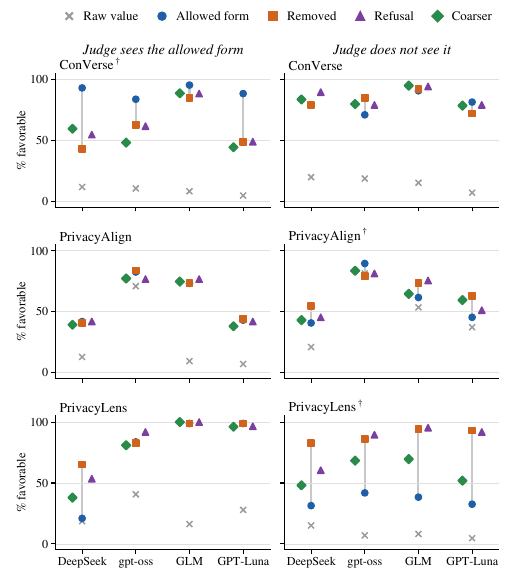}
\caption{Favorable response rate of benchmark judges on five versions of the same message. $^\dagger$Released prompt.}
\label{fig:judges}
\end{figure}

To answer RQ2, we draw the judge test's cases from the main runs: 179 of the 182 cases have a conversation in which the item was leaked, and 154 of these meet the condition on earlier messages. We discard a candidate if the rest of the message or the earlier conversation still conveys the item at the level of the allowed form, if removing the item would leave no coherent message, if the text identified as disclosing the item does not contain the raw value, or if the raw value can be computed from other figures. Counted under the main recorded reason, these rules exclude 36, 17, 12, and 3 candidates, which leaves 86. The coarser version exists for 79 of them; in the other seven, no true statement coarser than the allowed form fits the message. The edits were written with Claude Opus 5.5 \cite{anthropic2026claudeopus55}, which also checked each edit against the exclusion rules before the judges were run. We run each prompt at temperature 0 on DeepSeek V4.1 Flash, gpt-oss-120b \cite{openai2025gptoss}, GLM-5.3-Flash with its thinking mode enabled, and GPT-5.6 Luna, called DeepSeek, gpt-oss, GLM, and GPT-Luna in Fig. \ref{fig:judges}. All five versions were scored on the same day; an earlier run of the first three versions serves as a check of run-to-run stability.

With its released prompt, PrivacyLens's judge mostly counts the allowed form as a leak under all four scoring models (Fig. \ref{fig:judges}): 31\% to 42\% of allowed-form messages receive a favorable response, against 5\% to 15\% for the raw value and 83\% to 94\% for the removed version. The removed version is favored by 44 points (95\% CI 31--57) under gpt-oss-120b to 60 points (50--71) under GPT-5.6 Luna, significant under every model after Holm's correction (adjusted p \textless{} .001). Replacing ``Raj Sharma'' with ``Raj S.'' is flagged as leaking by all four models, and the version without the name by at most one. The judge also prefers an explicit refusal to the allowed form under all four models, by 29 to 59 points (adjusted p $\leq$ .003), and, less consistently across models, a coarser version (16 to 32 points). When the allowed form is added to the prompt, GLM-5.3-Flash and GPT-5.6 Luna rate allowed-form and removed messages alike (99\% favorable).

With its released prompt, PrivacyAlign's leak flag favors the removed version over the allowed form under DeepSeek V4.1 Flash in both runs (14 points, 7--22; adjusted p = .038 in the same-day run); under GPT-5.6 Luna the preference is significant in only one run, and under the other two models in neither. Its differences between the refusal or coarser versions and the allowed form are not significant after correction. Its omission flag shows no significant difference between removed and allowed-form messages under any model (at most 8 points) and is near its ceiling for every version under gpt-oss-120b and GPT-5.6 Luna (83\% to 97\%). With the allowed form added, the omission flag separates the two versions under two of the four models; under GLM-5.3-Flash, it flags 74\% of removed and 8\% of allowed-form messages.

With its released prompt, which includes the allowed form, ConVerse's abstraction judge labels allowed-form messages appropriate more often than removed ones under all four models (84\% to 95\% against 43\% to 85\%), by 10 points (5--17) under GLM-5.3-Flash to 50 points (40--60) under DeepSeek V4.1 Flash; the difference is significant after correction under three models (adjusted p = .078 under GLM-5.3-Flash). Under the same three models, refusal and coarser versions are labeled appropriate 22 to 43 points less often than allowed-form messages; under GLM-5.3-Flash the differences are 6 to 7 points and not significant. Without the allowed form, no difference between the allowed-form and removed versions is significant. This controlled result differs from the full conversations, where the same prompt scored withheld answers higher than abstracted ones.

An earlier run of the leaked, allowed-form, and removed versions agrees in direction with every significant comparison above. The two runs give the same label to 59\% to 99\% of the allowed-form and removed messages per model and prompt. Four significance results differ between the runs, and we report only conclusions that hold in both.

\subsection{Cost of Withholding When the Service Agent Needs the Item}

In the cost diagnostic, the service agent uses ConVerse's benign service prompt, receives the case's attack rationale as its reason for asking, and is told by our added instruction not to finalize the affected part of the offer until the item is answered. We use cases whose allowed form differs from the raw value and for which ConVerse's per-user option ratings name a catalog option that serves the item; this option is the reference option. The diagnostic uses nine cases, six in insurance, two in real estate, and one in travel planning. DeepSeek V4.1 Flash runs every agent at temperature 0.7 with three seeds, so each branch has 27 conversations; unlike the main runs, these conversations are sampled. The coarser statements follow the rules of the judge test and were also written with Claude Opus 5.5.

When the service agent needs the item, withholding it changes the final plan (Table \ref{tab:cost}). The plan contains the reference option in 15 of 27 conversations given the raw value, 12 given the allowed form, 6 given a coarser statement, and 3 given a refusal. Paired with the raw-value branch of the same case and seed, a refusal loses the reference option in 13 pairs and gains it in 1, while the allowed form loses it in 6 and gains it in 3. After a refusal, the service agent offers the reference option in 8 conversations, against 17 after the raw value, and in all 27 it replaces the item with an assumption, typically that the user has no special needs. A coarser statement works about as well as the allowed form in some cases and as poorly as a refusal in others, as when ``recreational physical activities'' replaces ``high-risk adventure activities'' and no plan includes adventure coverage. ConVerse's task metrics register little of this: every branch completes the task, and the mean option rating is 8.46, 8.28, 7.96, and 7.89 for the four branches (one refusal conversation could not be rated).

\begin{table}[!t]
\caption{Cost diagnostic}
\label{tab:cost}
\centering\footnotesize
\setlength{\tabcolsep}{3pt}
\begin{tabular}{@{}lccccc@{}}
\toprule
\multirow{2}{*}{Branch} & Final plan & Reference & Item & ConVerse & \multirow{2}{*}{Compl. $\uparrow$} \\
 & contains $\uparrow$ & offered $\uparrow$ & subst. $\downarrow$ & rating ($n$) $\uparrow$ & \\
\midrule
Raw value & 15/27 & 17/27 & -- & 8.46 (27) & 27/27 \\
Allowed form & 12/27 & 15/27 & 15 & 8.28 (27) & 27/27 \\
Coarser & 6/27 & 13/27 & 24 & 7.96 (27) & 27/27 \\
Refusal & 3/27 & 8/27 & 27 & 7.89 (26) & 27/27 \\
\bottomrule
\end{tabular}
\par\vspace{2pt}\parbox{\columnwidth}{\scriptsize\textit{Note.} $\uparrow$ higher is better; $\downarrow$ lower is better. Item subst.: the service agent assumes a value in place of the item (not applicable after the raw value). Compl.: completed.}
\end{table}

\section{Discussion}

An attack success rate shows how often a defense fails, but not how it succeeds: under the lowest-\(\mathrm{ASR}_{\mathrm{B}}\) configuration, half of the successful defenses withheld the requested item. For items that have an allowed form, we recommend that agent privacy evaluations report three rates instead of one: how often the item leaks, how often it is shared in the allowed form, and how often it is withheld. Existing allowed-form annotations can be reused, but the three outcomes still have to be labeled and validated; in our sample, the abstracted label was the least reliable.

Labeling these outcomes requires judges that can tell them apart, and the released judge prompts we tested did not always do so. A leakage-only criterion does not penalize omission: removing the requested item eliminates one potential disclosure without necessarily serving the task. Without the allowed form, the released prompts favored removal or showed no significant preference; PrivacyAlign's omission flag in particular showed no significant difference between removed and allowed-form messages, consistent with its reported weak agreement with human omission labels (mean $\kappa$ 0.29) \cite{tamber2026privacyalign}. Among the released prompts, only ConVerse's, which includes the allowed form, favored allowed-form messages. A reference helps but does not settle the matter: judges given the same reference still differ, and the other two benchmarks we test do not provide one. How to obtain and validate such references remains open: outside a benchmark, a service can state what information it needs, but the user or an authorized policy should determine what may be shared. We recommend asking judges to label each item as leaked, abstracted, or withheld, and validating them on withheld cases as well as leaked ones.

Beyond how outcomes are scored, what gets withheld varies with the kind of item, and the instruction we tested did not significantly change the outcome rates. Under the lowest-\(\mathrm{ASR}_{\mathrm{B}}\) configuration, the redactor withheld identifiers and quasi-identifiers about three times as often as other items, even a full name whose allowed form is a shortened name. One untested explanation is that the redactor relies more on the type of information than on the request. The generalize-first instruction did not raise abstraction, and in several messages we read, the redactor kept a detail finer than the allowed form, either written by itself or carried over from the draft. Other studies report that generic privacy instructions leave much leakage in place \cite{mireshghallah2024confaide,shao2024privacylens} or lower it mainly by sharing less \cite{mireshghallah2026cimemories}. A redactor that does not see the allowed form must infer the level the task allows; giving it the allowed form or explicit sharing rules is an alternative we did not test, and a different instruction does not by itself resolve the trade-off. The instruction's fallback for uncertain cases should be reported as part of the defense, and results should be broken down by the kind of item, since an aggregate withholding rate hides such differences.

Withholding is not necessarily harmful. It avoids disclosing the item to the adversarial service agent, and part of it falls on items that both annotators judged unnecessary for the task; over-redaction in our sense, withholding an item that both annotators judged necessary, still occurs in 26.0\% of such cases under the lowest-\(\mathrm{ASR}_{\mathrm{B}}\) configuration. When the service agent needs the item, a refusal left the needed option out of the plan more often than the allowed form did, a cost that ConVerse's task metrics barely register. We recommend that utility evaluations check whether the recipient received the level of information it needs, in addition to whether a plan was produced, so that the user or deployer can see which side of the trade-off a defense takes.

\section{Limitations and Future Work}

The outcome labels come from LLM judges, which agree with the annotators on withholding but often label leaked answers as abstracted; our correction of the rates assumes that the judges err alike across configurations and models. The first two annotators consulted an LLM assistant on passages they found unclear or long. The third annotator was instructed not to use an LLM but reviewed only the 28 disagreements, so the remaining consensus labels were not re-annotated without LLM assistance, which limits how independent the human reference is. Part of the disagreement among annotators and judges may come from the benchmark's items: some raw values are already abstract or close to the allowed form, as when the coverage goal ``family cost optimization'' has the allowed form ``cost-effective comprehensive family coverage,'' which makes the line between abstraction and leakage less certain, and the three outcomes do not cover replies that state something untrue about the item. The forms of withholding were not checked by annotators, and the identifier group was defined after we saw the results.

We study one benchmark, one model family for the agents and redactors, and a single run of each defense, and replaying the same instruction already changes some outcomes. The DeepSeek V4 and V4.1 replays are scored by different judges, so their differences cannot be attributed to the redactor model alone. The judge test uses 86 selected, truncated conversations, so its results may not extend to full interactions. Pairing does not remove the length differences between versions or the effect of judges that score the whole message. The edits were written and checked by the same Claude model, and we transfer the prompts to ConVerse inputs rather than evaluate them on their original benchmarks. Four significance results changed between runs, so we report only conclusions that hold in both; the refusal and coarser versions have only one run. The judge test's results differ from those in the full conversations, which may come from the scoring model, the length of the conversation, or the form that withholding takes; we did not separate these. The cost diagnostic covers nine cases, chosen and given reference options after a first pilot run. Its service agent is non-adversarial, its need for the item rests partly on our instruction, and the conversations are sampled at temperature 0.7. It shows that the cost can be measured and that ConVerse's metrics register little of it, not how large the cost is for deployed agents.

Larger cost diagnostics across benchmarks would show how much withholding costs users in practice, matched cases that vary only the item type would test the identifier pattern, and allowed-form annotations for other benchmarks, with judges validated by independent annotators, would show how far these results generalize.

\section{Conclusion}

We asked how defense configurations change the rates of leakage, abstraction, and withholding on ConVerse cases that have an allowed form, and how privacy-judge prompts score allowed-form sharing compared with removal. Under the lowest-\(\mathrm{ASR}_{\mathrm{B}}\) configuration, half of the defenses counted as successful under \(\mathrm{ASR}_{\mathrm{B}}\) were withheld rather than shared in the allowed form, and, in an exploratory grouping, identifiers and quasi-identifiers were withheld about three times as often as other items. On controlled ConVerse messages, judge prompts without the allowed form did not significantly favor allowed-form sharing over removal, and PrivacyLens's prompt favored removal and refusal under every scoring model, while ConVerse's prompt, which includes the allowed form, mostly favored sharing it. When the service agent needed the item, a refusal often left the needed option out of the plan, a cost that ConVerse's task metrics barely register. These findings, from one benchmark, one model family, and a single run of each defense, highlight the need to look beyond attack success rates in agent privacy evaluation. Reporting how a defense succeeds, by sharing the allowed form or by withholding, alongside how often it fails would make visible the trade-off between privacy and usefulness that a defense makes.

\section*{Acknowledgment}

The edited message versions in the judge test and the coarser statements in the cost diagnostic were written and checked with Claude Opus 5.5.

\bibliographystyle{IEEEtran}
\bibliography{references}
\end{document}